\documentclass[preprint,amsmath,amssymb,aps,pra,longbibliography]{revtex4-1}

\usepackage[margin=0.75in, top=1in, bottom=0.85in]{geometry}

\usepackage[final,letterspace=-0]{microtype}
\usepackage[colorlinks=true, linkcolor=blue, urlcolor=blue, citecolor=blue, anchorcolor=blue]{hyperref}

\usepackage{mathpazo} 
\usepackage{upgreek}

\usepackage{graphicx}
\usepackage{dcolumn}
\usepackage{bm}
\usepackage{helvet}

\begin{document}

\title{Secure Stokes communications with partially coherent light}

\author{Abbas Shiri$^{1}$, Amin Hashemi$^{1}$, Mukund Balasubramanian$^{1}$, \\Bahaa E. A. Saleh$^{1}$, Andrea Blanco-Redondo$^{1}$, and Ayman F. Abouraddy$^{1}$}
\email{Corresponding author: raddy@creol.ucf.edu}
\affiliation{$^{1}$CREOL, The College of Optics \& Photonics, University of Central Florida, Orlando, FL 32816, USA}




\begin{abstract}
In optical communications, the cornerstone of worldwide inter-connectivity, information is typically encoded in the amplitude and/or phase of a lightfield mode. This information is vulnerable to an eavesdropper tapping power from the mode, which is usually remedied through cryptographic encryption. The prospect of quantum computing re-exposes this vulnerability and has motivated the development of communication schemes whose security is founded upon unique properties of quantum states of light. While these may provide absolute security, they nevertheless pose implementation difficulties such as precluding the use of optical amplifiers. Here we harness the random fluctuations intrinsic to partially coherent light to realize a secure Stokes-communications (S-Comm) scheme in which information is encoded in the statistical correlations between optical modes rather than in the amplitude or phase of any given mode. Each bit is thereby `delocalized' and shared between multiple random modes that can be routed separately without reference signals. Decoding requires processing the modes collectively, and an eavesdropper having access to a single mode cannot recover information by monitoring its average power (which is time-independent) or by analyzing its fluctuations (whose statistics are independent of the transmitted bits). We present a proof-of-principle experiment for secure bimodal S-Comm in which two data streams are transmitted securely without crosstalk over an optical channel comprising a pair of single-mode fibers while leveraging standard optical-communication components, including optical amplifiers, in addition to photonic integrated circuits that encode and multiplex the data streams at the S-Comm transmitter, and then demultiplex and decode them at the S-Comm receiver. Our structured-coherence approach thereby unlocks the potential for seamlessly integrating secure S-Comm into existing optical communications networks.
\end{abstract}

\maketitle

The emergence of quantum computing poses a threat to secure communication protocols that exploit asymmetric cryptosystems based on the computational complexity of certain mathematical operations \cite{Mollin03Book}. Although physically secure communication strategies have been developed (e.g., chaos-based communications \cite{Cuomo93PRL,Lau03Book}), the primary approach currently pursued is quantum communications \cite{Gisin02RMP,Pirandola20AOP,Luo23Light} that exploits the exotic properties of nonclassical light \cite{Ekert91PRL,Bennett92PRL,Xu20RMP}. Nevertheless, the security provided by quantum communications comes at the price of implementational challenges, such as the preclusion of optical amplifiers to extend the transmission distance, which necessitates developing substitute methodologies such as quantum repeaters \cite{Azuma23RMP}. A secure optical-communication scheme that makes use of classical light and offers the potential for seamless integration into existing communication networks would provide a complementary alternative in key settings such as long-haul communications.

The standard strategy in optical communications is to encode information in the amplitude and/or phase of an optical mode \cite{Agrawal21Book}, whether spectral \cite{Brackett90IEEEJSAC}, temporal \cite{Fouli07IEEEMag}, polarization \cite{Ip07JLT}, or spatial \cite{Winzer13chapter,Richardson13NP,Willner15AOP}. An under-exploited degree-of-freedom of light in this context is that of `coherence' \cite{Mandel65RMP}, which has been utilized in sensing \cite{Brooks85JLT} and communications multiplexing \cite{Goedgebuer87IEEEJQE,Griffin95JLT}. Such schemes -- similarly to chaos-based information transfer -- typically require transmission of an optical reference for their realization, which thwarts their utility. Nevertheless, partially coherent light has recently forged new inroads into optical signal processing, including applications in optical computing \cite{Dong24Nature}, cryptography \cite{Liu25LPR}, and spectroscopy \cite{Miller25Optica}, which suggests reconsidering the utility of partial coherence in optical communications. Recent examples in this vein include a demonstration of scattering-immune communications \cite{Harling25APLP} that exploits the coherence rank \cite{Harling24PRA,Harling24PRA2} as the information carrier, and a theoretical proposal for multiplexing $\tfrac{1}{2}N_{\mathrm{f}}(N_{\mathrm{f}}-1)$ data streams in the mutual coherence of $N_{\mathrm{f}}$ spatial modes \cite{Nardi22OL}.

We recently established a theoretical framework for exploiting partially coherent light spanned by $N_{\mathrm{f}}$~modes in a scheme we call `Stokes communications' (S-Comm), which can be deployed over a variety of multimode optical channels \cite{Abouraddy26JOSAA1,Abouraddy26JOSAA2,Abouraddy26HSorthogonality}. Such a field is represented by an $N_{\mathrm{f}}\times N_{\mathrm{f}}$ Hermitian, positive-semidefinite coherence matrix $\mathbf{G}$ \cite{Gamo64PO,Waller12NP,Abouraddy26AOP} identified by~$N_{\mathrm{f}}^{2}$ real modal Stokes parameters \cite{Kimura03PLA,Bertlmann08JPA}, each of which may serve as an independent information carrier associated with one of the $N_{\mathrm{f}}^{2}$ Hilbert-Schmidt (HS) orthogonal field configurations \cite{Schwinger60PNAS,Hioe81PRL,Siewert22JPC} that can be constructed from $N_{\mathrm{f}}$ orthogonal modes \cite{Abouraddy26HSorthogonality}. These $N_{\mathrm{f}}^{2}$ information channels can be divided into two classes \cite{Abouraddy26JOSAA1,Abouraddy26JOSAA2}: $N_{\mathrm{f}}$~`public' channels in which the information is encoded in the modal amplitudes, and $N_{\mathrm{f}}(N_{\mathrm{f}}-1)$ `secure' channels in which the information is encoded in the statistical correlations between pairs of modes. An eavesdropper tapping power from one mode of a secure channel cannot retrieve information by monitoring its power level or by statistical analysis of the field fluctuations. Only simultaneous access to the relevant modes and processing them collectively allows retrieving the encoded bits, thus providing a new form of secure optical communications.

However, leveraging multimode partially coherent light (or `structured coherence' \cite{Abouraddy26AOP,Abouraddy26OPN}) as a communications resource necessitates developing a new suite of experimental strategies in lieu of traditional free-space systems \cite{Gbur10PO,Korotkova20PO}. In this regard, demonstrations over the past year of on-chip reconstruction \cite{Hashemi26APLP,Hashemi26arxiv4Modes,Hashemi26LPR3modes} and diagonalization \cite{roques2024Light,Mor26NP,Hashemi26Diagonalization} of unknown coherence matrices confirm that the scalability and interferometric stability inherent to integrated photonics \cite{Capmany20Book} enable sophisticated processing of structured coherence, thus providing impetus for capitalizing on its prospects in optical communications. 

Here, we present the first experimental demonstration of secure optical communications harnessing the structured coherence of classical light. We encode two independent digitized data streams -- potentially at different data rates -- in the mutual coherence of a bimodal optical field transmitted over an optical channel comprising two single-mode fibers (SMFs). Each data stream is `delocalized' and shared between the two SMFs, which may follow different routes in an optical network before reaching the intended receiver, while maintaining time-independent average power. Because the information is encoded in the mutual coherence of the field, no optical reference needs to be shared between the transmitter and receiver. The S-Comm transmitter is constructed of conventional optical components for signal modulation before carrying out two tasks in a photonic integrated circuit comprising a mesh of programmable Mach-Zehnder interferometers (MZIs) \cite{Bogaerts20Nature}: Stokes-encoding that associates the data streams with HS-orthogonal fields, and Stokes-multiplexing that produces a bimodal field launched into a two-mode optical channel (e.g., polarization modes in an SMF, a pair of modes in a multimode fiber, or a pair of free-space modes). The channel utilized here comprising an SMF pair emphasizes the secure aspect of S-Comm. An eavesdropper having access to either SMF cannot uncover information by monitoring the signal level (which is time-independent) nor by statistical analysis of the field fluctuations (whose statistical moments are independent of the underlying bits). At the S-Comm receiver, we make use of a photonic chip for Stokes-demultiplexing and decoding in which the processes implemented at the S-Comm transmitter are reversed, followed by balanced photodetectors whose differential signals retrieve the data streams. We address two critical channel impairments that are unique to S-Comm: introduction of random relative modal phases that may mix the two data streams, which we eliminate using calibration bits accompanying each data packet, and relative modal amplitudes that reduce the signal throughput, which is remedied by adjusting the channel amplification levels. We verify the stability of S-Comm by the continuous transmission of videos and recovering them from raw data without implementing error-correction. in This proof-of-principle experiment performed at data rates up to 20~Mb/s -- limited by the spectral linewidth of the laser used as a source -- indicates the feasibility of deploying secure S-Comm into existing optical communication networks.

\section*{Results}

\noindent
\textbf{Concept of secure bimodal S-Comm}

\begin{figure*}[t!]
\centering
\includegraphics[width=17.7cm]{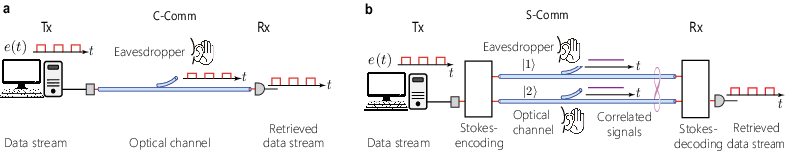}
\caption{\textbf{Conventional communications (C-Comm) and secure bimodal Stokes communications (S-Comm).} (a) In C-Comm, a digitized data stream $e(t)$ modulates the amplitude of a mode (here the fundamental mode of an SMF) via OOK at the transmitter (TX). The data stream is retrieved by measuring the amplitude -- whether at the target receiver (RX) or by an eavesdropper. (b) In secure bimodal S-Comm, a data stream $e(t)$ is encoded in the statistical correlations between two modes in a partially coherent field via Stokes-encoding at the S-Comm transmitter. The average power for each mode in the optical channel comprising two SMFs is time-independent. Therefore, the data stream is not available to an eavesdropper tapping either SMF. Stokes-decoding at the S-Comm receiver retrieves the data stream from the two channel modes. Moreover, two such data streams can be multiplexed securely in this optical channel.}
\label{Fig:Concept}
\end{figure*}

\noindent
The basic optical schemes for conventional communications (C-Comm) and secure bimodal S-Comm are illustrated in Fig.~\ref{Fig:Concept}. In C-Comm (Fig.~\ref{Fig:Concept}a), a digitized data stream $e(t)$ modulates an optical mode via on-off keying (OOK) before transmission over an optical channel (here an SMF), whereupon an eavesdropper tapping the channel readily retrieves the data stream. By contrast, in S-Comm the data stream $e(t)$ is encoded in the statistical correlations between two modes denoted $|1\rangle$ and $|2\rangle$ in the Dirac notation \cite{Abouraddy26AOP} (Fig.~\ref{Fig:Concept}b), a process we refer to as Stokes-encoding. The bits are shared between the modes and are delocalized when the SMFs are routed separately. No modulation appears in either transmitted optical signal, and an eavesdropper tapping power from an SMF obtains no information. Rather, the eavesdropper must have access to both SMFs to recover the transmitted bits. At the S-Comm receiver, the data stream is retrieved via Stokes-decoding that reverses the process implemented at the S-Comm transmitter.

\vspace{3mm}
\noindent
\textbf{Coherence modulation for S-Comm}

\begin{figure*}[t!]
\centering
\includegraphics[width=17.7cm]{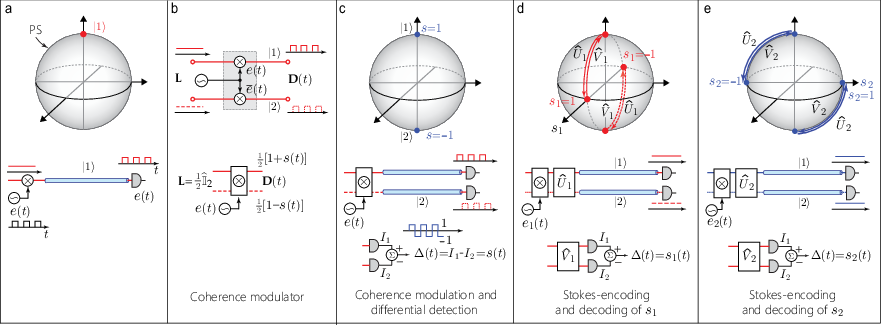}
\caption{\textbf{Concept of secure bimodal S-Comm.} (a) Transmitting a digitized data stream $e(t)$ via C-Comm. We depict the representation of the mode $|1\rangle$ on the Poincar{\'e} sphere (PS) and a schematic of the C-Comm OOK modulation and detection schemes. The data stream $e(t)$ can be retrieved by an eavesdropper tapping power from the SMF constituting the optical channel. (b) Schematic of a coherence modulator that encodes the digitized data stream $e(t)$ into an incoherent bimode $\mathbf{L}=\tfrac{1}{2}\hat{\mathbb{I}}_{2}$ to yield the coherence-modulated bimode $\mathbf{D}(t)$; $e(t)$ modulates one mode and $\bar{e}(t)=1-e(t)$ the other. We also depict the symbol we use hereafter for a coherence modulator. (c) Representation of $\mathbf{D}(t)$ on the PS comprising modes $|1\rangle$ and $|2\rangle$ corresponding to the PS poles. The optical channel now comprises a pair of SMFs. An eavesdropper with access to either SMF can retrieve the data. (d) Converting $\mathbf{D}_{1}(t)$ into the Stokes-encoded bimode $\mathbf{P}_{1}(t)$ via the Stokes-encoding unitary $\hat{U}_{1}$ renders the power levels in both SMFs time-independent, yet $s_{1}(t)=2e_{1}(t)-1$ is retrieved at the S-Comm receiver via the Stokes-decoding unitary $\hat{V}_{1}=\hat{U}_{1}^{\dagger}$ followed by differential detection to obtain $\Delta_{1}(t)=s_{1}(t)$. An eavesdropper having access to one mode cannot retrieve information. (e) Converting $\mathbf{D}_{2}(t)$ into $\mathbf{P}_{2}(t)$ via $\hat{U}_{2}$ renders the power levels in both SMFs time-independent, yet $s_{2}(t)$ is retrieved at the S-Comm receiver via $\hat{V}_{2}=\hat{U}_{2}^{\dagger}$ followed by differential detection to obtain $\Delta_{2}(t)=s_{2}(t)$.}
\label{Fig:Theory}
\end{figure*}

\noindent
The distinction between C-Comm and S-Comm can be elucidated via their representation on the Poincar{\'e} sphere (PS; Fig.~\ref{Fig:Theory}a) in a real 3D Stokes space \cite{Abouraddy26AOP}. The two PS poles correspond to the modes $|1\rangle=\left(\!\footnotesize{\begin{array}{c}1\\0\end{array}}\!\right)$ and $|2\rangle=\left(\!\footnotesize{\begin{array}{c}0\\1\end{array}}\!\right)$ \cite{Abouraddy26AOP}, and conventional OOK of mode $|1\rangle$ via the digitized data stream $e(t)$ yields a field that is vulnerable to eavesdropping (Fig.~\ref{Fig:Theory}a). In contrast, a partially coherent bimodal optical field (or `bimode' \cite{Saleh25book}) is represented by a $2\times2$ Hermitian, unity-trace, positive semi-definite coherence matrix $\mathbf{G}=\left(\!\footnotesize{\begin{array}{cc}
G_{11}&G_{12}\\G_{21}&G_{22}
\end{array}}\!\right)$, where $G_{12}=\langle E_{1}E_{2}^{*}\rangle=G_{21}^{*}$, $E_{1}$ and $E_{2}$ are the complex field amplitudes associated with modes $|1\rangle$ and $|2\rangle$, respectively, $\langle\cdot\rangle$ is an ensemble average, and the real diagonal elements $G_{11}$ and $G_{22}$ are the modal weights (the power fractions associated with each mode) \cite{Gamo64PO,Wolf07Book,Abouraddy19Optica,Abouraddy26AOP}. We express $\mathbf{G}$ in terms of real Stokes parameters $\{s_{j}\}$:
\begin{equation}
\mathbf{G}=\frac{1}{2}\sum_{j=0}^{3}s_{j}\hat{\sigma}_{j}=\tfrac{1}{2}\left(\begin{array}{cc}1+s_{3}&s_{1}-is_{2}\\s_{1}+is_{2}&1-s_{3}\end{array}\right)=\tfrac{1}{2}\{\hat{\mathbb{I}}_{2}+\vec{s}\cdot\vec{\sigma}\},
\end{equation}
where $\vec{\sigma}=(\hat{\sigma}_{1},\hat{\sigma}_{2},\hat{\sigma}_{3})$ are the Pauli matrices, $\hat{\sigma}_{1}=\left(\!\!\footnotesize{\begin{array}{cc}0&1\\1&0\end{array}}\!\!\right)$, $\hat{\sigma}_{2}=\left(\!\!\footnotesize{\begin{array}{cc}0&-i\\i&0\end{array}}\!\!\right)$, $\hat{\sigma}_{3}=\left(\!\!\footnotesize{\begin{array}{cc}1&0\\0&-1\end{array}}\!\!\right)$; $\hat{\sigma}_{0}=\hat{\mathbb{I}}_{2}$ is the identity matrix; and $\vec{s}=(s_{1},s_{2},s_{3})$ is the Stokes vector representing $\mathbf{G}$ as a point in Stokes space.

In secure bimodal S-Comm, we start with a pair of mutually uncorrelated, equal-power modes described by the coherence matrix $\mathbf{L}=\tfrac{1}{2}\hat{\mathbb{I}}_{2}$. A data stream $e(t)$ is encoded into the bimode $\mathbf{L}$ via a `coherence modulator' \cite{Abouraddy26JOSAA1} comprising two conventional modulators, one driven by $e(t)$ and the other by $\bar{e}(t)=1-e(t)$ (Fig.~\ref{Fig:Theory}b). This yields a `coherence-modulated' bimode $\mathbf{D}(t)=\tfrac{1}{2}\left(\!\footnotesize{\begin{array}{cc}1+s(t)&0\\0&1-s(t)\end{array}}\!\right)$, where $s(t)=2e(t)-1$. The modal weights are complementary, $I_{1}(t)=G_{11}=\tfrac{1}{2}\{1+s(t)\}$ and $I_{2}(t)=G_{22}=\tfrac{1}{2}\{1-s(t)\}$, so differential detection yields $\Delta(t)=I_{1}(t)-I_{2}(t)=s(t)$ (Fig.~\ref{Fig:Theory}c). In general, differential detection measures the length of the Stokes vector $\vec{s}$ along the vertical axis in Stokes space. An eavesdropper tapping power from one SMF can still recover the data stream.

\vspace{3mm}
\noindent\textbf{Stokes-encoding and decoding for a single data stream in S-Comm}

\noindent
Stokes-encoding involves rotating the representation of $\mathbf{D}(t)$ in Stokes space via the unitary $\hat{U}_{1}=\tfrac{1}{\sqrt{2}}\left(\!\footnotesize{\begin{array}{cc}1&-1\\1&1\end{array}}\!\right)$ or $\hat{U}_{2}=\tfrac{1}{\sqrt{2}}\left(\!\footnotesize{\begin{array}{cc}1&i\\i&1\end{array}}\!\right)$, which are the Clifford unitaries that convert Pauli matrices into each other \cite{Abouraddy26JOSAA1}. Consider the bimode $\mathbf{D}_{1}(t)=\tfrac{1}{2}\left(\!\footnotesize{\begin{array}{cc}1+s_{1}(t)&0\\0&1-s_{1}(t)\end{array}}\!\right)$ encoding the data stream $e_{1}(t)$, whose Stokes vector $\vec{s}_{1}$ lies on the vertical axis in Stokes space (Fig.~\ref{Fig:Theory}c). The unitary $\hat{U}_{1}$ converts $\mathbf{D}_{1}(t)$ into the Stokes-encoded bimode $\mathbf{P}_{1}(t)=\hat{U}_{1}\mathbf{D}_{1}(t)\hat{U}_{1}^{\dagger}=\tfrac{1}{2}\left(\!\footnotesize{\begin{array}{cc}1&s_{1}(t)\\s_{1}(t)&1\end{array}}\!\right)$, whose Stokes vector now lies in the equator plane (Fig.~\ref{Fig:Theory}d). Here, the \textit{real part} of the off-diagonal element of $\mathbf{P}_{1}(t)$ encodes the data stream. Alternatively, the bimode $\mathbf{D}_{2}(t)=\tfrac{1}{2}\left(\!\footnotesize{\begin{array}{cc}1+s_{2}(t)&0\\0&1-s_{2}(t)\end{array}}\!\right)$ encoding $e_{2}(t)$ can be transformed via $\hat{U}_{2}$ into the Stokes-encoded bimode $\mathbf{P}_{2}(t)=\hat{U}_{2}\mathbf{D}_{2}(t)\hat{U}_{2}^{\dagger}=\tfrac{1}{2}\left(\!\footnotesize{\begin{array}{cc}1&-is_{2}(t)\\is_{2}(t)&1\end{array}}\!\right)$ whose Stokes vector also lies on the equator (Fig.~\ref{Fig:Theory}e). Here, the \textit{imaginary part} of the off-diagonal element of $\mathbf{P}_{2}(t)$ encodes the data stream. In both $\mathbf{P}_{1}(t)$ and $\mathbf{P}_{2}(t)$, the data stream is shared between two modes whose modal weights are time-independent, and differential detection of $\mathbf{P}_{1}(t)$ or $\mathbf{P}_{2}(t)$ yields $\Delta(t)=0$. Stokes-decoding unitaries rotate the Stokes vector from the equator plane back to the vertical axis in Stokes space: $\hat{V}_{1}=\hat{U}_{1}^{\dagger}$ rotates $\vec{s}_{1}$ for $\mathbf{P}_{1}(t)$ from the equator to the vertical axis (Fig.~\ref{Fig:Theory}d), and differential detection retrieves the data stream $\Delta_{1}(t)\propto s_{1}(t)$. Similarly, $\hat{V}_{2}=\hat{U}_{2}^{\dagger}$ rotates $\vec{s}_{2}$ of $\mathbf{P}_{2}(t)$ back to the vertical axis (Fig.~\ref{Fig:Theory}e), and $\Delta_{2}(t)\propto s_{2}(t)$.

\vspace{3mm}
\noindent\textbf{Stokes-multiplexing and demultiplexing for secure S-Comm}

\begin{figure*}[t!]
\centering
\includegraphics[width=17.0cm]{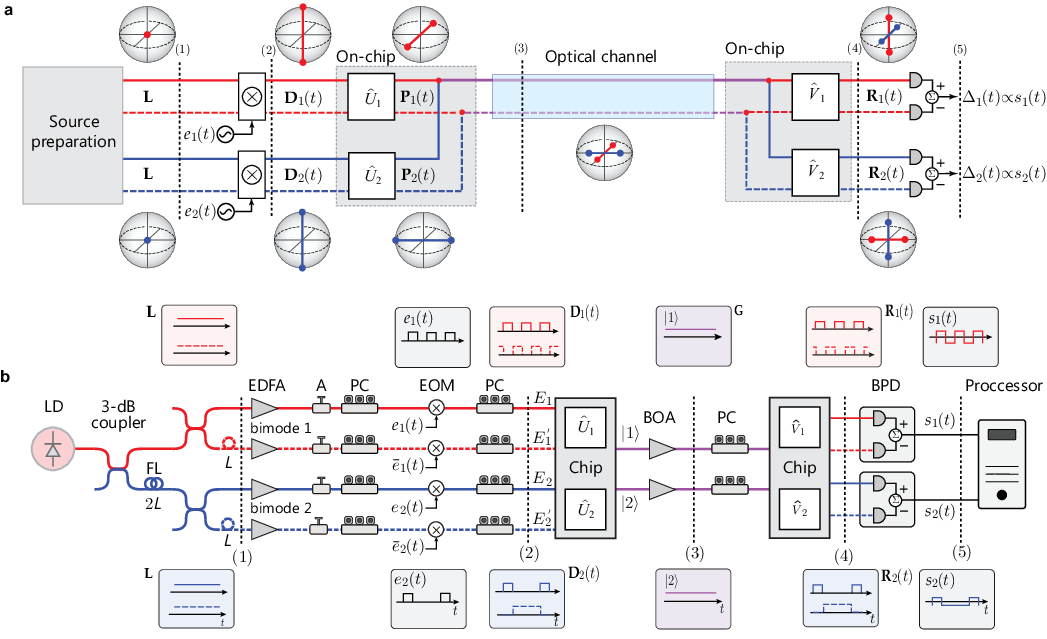}
\caption{\textbf{Setup for secure bimodal S-Comm.} (a) Block diagram and (b) experimental implementation for secure bimodal S-Comm. LD: Laser diode, FL: fiber loop, EDFA: erbium-doped fiber amplifier, A: attenuator, EOM: electro-optic modulator, PC: polarization controller, BOA: booster optical amplifier, BPD: balanced photodetector. We identify planes~(1) through~(5) throughout the S-Comm system for which we plot the representation on the PS in (a) and a representative optical signal in (b). In plane~(1), the modal amplitudes for $\mathbf{L}$ are equal, uncorrelated, and time-independent, corresponding to the PS center. In plane~(2), the modal weights for $\mathbf{D}_{1}(t)$ and $\mathbf{D}_{2}(t)$ display amplitude modulation corresponding to the data streams $e_{1}(t)$ and $e_{2}(t)$, respectively, and are represented on the vertical axis in Stokes space. In plane~(3), the modal weights for $|1\rangle$ and $|2\rangle$ in the optical channel are time-independent, and the Stokes vectors associated with both data streams lie in the equator plane. In plane~(4), $\mathbf{R}_{1}(t)$ and $\mathbf{R}_{2}(t)$ display time-varying modal weights atop a background, and the Stokes vector for one data stream lies on the vertical axis while the other remains in the equator plane. In plane~(5), the two background-free data streams $s_{1}(t)$ and $s_{2}(t)$ are recovered without crosstalk via differential detection.}
\label{Fig:Setup}
\end{figure*}

\noindent
To multiplex two data streams in secure bimodal S-Comm without crosstalk, we ensure that the optical signals employed are all mutually uncorrelated \cite{Abouraddy26JOSAA1,Abouraddy26JOSAA2}, and that the field configurations associated with the multiplexed data streams are HS-orthogonal \cite{Abouraddy26HSorthogonality}. The bimodal S-Comm system sketched in Fig.~\ref{Fig:Setup}a enables securely multiplexing \textit{two} data streams over the same pair of modes $|1\rangle$ and $|2\rangle$. We prepare two incoherent, mutually uncorrelated bimodes, one of which is coherence-modulated by the data stream $e_{1}(t)$ to yield $\mathbf{D}_{1}(t)$ that is transformed by $\hat{U}_{1}$ into $\mathbf{P}_{1}(t)$, while the second bimode is coherence-modulated by $e_{2}(t)$ to yield $\mathbf{D}_{2}(t)$ that is transformed by $\hat{U}_{2}$ into $\mathbf{P}_{2}(t)$. Combining mode $|1\rangle$ from $\mathbf{P}_{1}(t)$ and $\mathbf{P}_{2}(t)$, and similarly combining mode $|2\rangle$ from $\mathbf{P}_{1}(t)$ and $\mathbf{P}_{2}(t)$, yields the bimodal field:
\begin{equation}\label{eq:GeneralG}
\mathbf{G}(t)=\frac{1}{2}\left\{\mathbf{P}_{1}(t)+\mathbf{P}_{2}(t)\right\}=\frac{1}{4}\left(\begin{array}{cc}
2&s_{1}(t)-is_{2}(t)\\s_{1}(t)+is_{2}(t)&2
\end{array}\right),
\end{equation}
which multiplexes $e_{1}(t)$ and $e_{2}(t)$ into modes $|1\rangle$ and $|2\rangle$ with time-independent modal weights. Adding the coherence matrices $\mathbf{P}_{1}(t)$ and $\mathbf{P}_{2}(t)$ when combining the bimodes is valid only because we started from mutually uncorrelated bimodes, otherwise contributions from the cross-correlations between $\mathbf{P}_{1}(t)$ and $\mathbf{P}_{2}(t)$ must be included \cite{Abouraddy26OL,Abouraddy26AOP,Abouraddy26JOSAA1}. 

Although the fields corresponding to $\mathbf{P}_{1}(t)$ and $\mathbf{P}_{2}(t)$ are \textit{not} orthogonal in the usual sense, they are HS-orthogonal: $\mathrm{Tr}\left\{(\mathbf{P}_{1}(t)-\tfrac{1}{2}\hat{\mathbb{I}}_{2})(\mathbf{P}_{2}(t)-\tfrac{1}{2}\hat{\mathbb{I}}_{2})\right\}=\vec{s}_{1}(t)\cdot\vec{s}_{2}(t)=0$; that is, the associated real Stokes vectors $\vec{s}_{1}$ and $\vec{s}_{2}$ are \textit{geometrically} orthogonal in Stokes space \cite{Abouraddy26HSorthogonality}. Meeting this condition is critical to successfully retrieve the data streams without crosstalk \cite{Abouraddy26JOSAA1,Abouraddy26JOSAA2,Abouraddy26HSorthogonality}. At the S-Comm receiver, we prepare two copies of the bimode $\mathbf{G}$ (Eq.~\ref{eq:GeneralG}): one copy is transformed by $\hat{V}_{1}$ to yield the bimode $\mathbf{R}_{1}(t)$, and the other is transformed by $\hat{V}_{2}$ to $\mathbf{R}_{2}(t)$, where:
\begin{equation}\label{eq:R12matrices}
\mathbf{R}_{1}(t)=\hat{V}_{1}\mathbf{G}(t)\hat{V}_{1}^{\dagger}=\frac{1}{4}\left(\!\!\!\!\begin{array}{cc}
2+s_{1}(t)&-is_{2}(t)\\is_{2}(t)&2-s_{1}(t)
\end{array}\!\!\!\!\right)\!,\;\;\;\;
\mathbf{R}_{2}(t)=\hat{V}_{2}\mathbf{G}(t)\hat{V}_{2}^{\dagger}=\frac{1}{4}\left(\!\!\!\!\begin{array}{cc}
2+s_{2}(t)&s_{1}(t)\\s_{1}(t)&2-s_{2}(t)
\end{array}\!\!\!\!\right),
\end{equation}
so that differential detection of $\mathbf{R}_{1}(t)$ yields $\Delta_{1}(t)\propto s_{1}(t)$, and of $\mathbf{R}_{2}(t)$ yields $\Delta_{2}(t)\propto s_{2}(t)$, thereby concluding the secure bimodal S-Comm protocol. Because the HS-orthogonality of a pair of bimodes is a unitary invariant, $\mathbf{R}_{1}(t)$ and $\mathbf{R}_{2}(t)$ are also HS-orthogonal. Hence, if one bimode lies on the vertical axis in Stokes space (thus contributing to differential detection), then the other bimode is guaranteed to lie in the equator plane (thus \textit{not} contributing to differential detection). This allows the recovery of both data streams without crosstalk.

\vspace{3mm}
\noindent
\textbf{Experimental setup}

\noindent
The setup depicted in Fig.~\ref{Fig:Setup}b starts with an SMF-coupled laser diode at a wavelength $\lambda_{\mathrm{o}}\approx1550$~nm and coherence length $L_{\mathrm{o}}$. We prepare 4 equal-power spatial modes that are rendered mutually uncorrelated by inserting SMF lengths (Methods, Optical source preparation) to guarantee that any pair of modes is separated by a path length of at least $L=500$~m$\gg L_{\mathrm{o}}$ (Supplementary Note~1). The 4~modes are arranged into two bimodes described each by the coherence matrix $\mathbf{L}=\tfrac{1}{2}\hat{\mathbb{I}}_{2}$ and we place an optical amplifier in the path of each mode to compensate for system losses (Methods, Optical amplification). Each bimode traverses a pair of electro-optical modulators (EOMs): one mode is modulated by the digitized data stream $e_{j}(t)$ and the other by $\bar{e}_{j}(t)=1-e_{j}(t)$ to produce the coherence-modulated bimodes $\mathbf{D}_{j}(t)$, $j=1,2$ (Methods, Optical modulation). 

The bimodes are coupled to a photonic integrated circuit (iPronics, Smartlight Processor) comprising an MZI mesh (Extended Data Fig.~1) that realizes the unitaries $\hat{U}_{1}$ and $\hat{U}_{2}$ (Methods, On-chip photonic circuits; Extended Data Fig.~2a,b) to produce the Stokes-encoded bimodes $\mathbf{P}_{1}(t)$ and $\mathbf{P}_{2}(t)$ and Stokes-multiplex them into two modes, which are out-coupled from the chip to an optical channel comprising a pair of $\sim10$-m-long SMFs. When the data stream $e_{1}(t)$ is employed and $e_{2}(t)$ is not, then $\mathbf{G}(t)=\mathbf{P}_{1}(t)$; conversely, when $e_{2}(t)$ is employed and $e_{1}(t)$ is not, then $\mathbf{G}(t)=\mathbf{P}_{2}(t)$; otherwise $\mathbf{G}(t)$ is given by Eq.~\ref{eq:GeneralG}. The signals are amplified in the optical channel before re-coupling to a photonic chip implementing the Stokes-decoding unitaries $\hat{V}_{1}$ and $\hat{V}_{2}$ on $\mathbf{G}$ to yield Stokes-decoded bimodes $\mathbf{R}_{1}(t)$ and $\mathbf{R}_{2}(t)$, respectively (Extended Data Fig.~2c,d). The 4 modes are out-coupled from the chip to a pair of balanced photodetectors that produce the differential electrical signals $\Delta_{1}(t)$ and $\Delta_{2}(t)$ (Methods, Optical detection).

\begin{figure*}[t!]
\centering
\includegraphics[width=17.7cm]{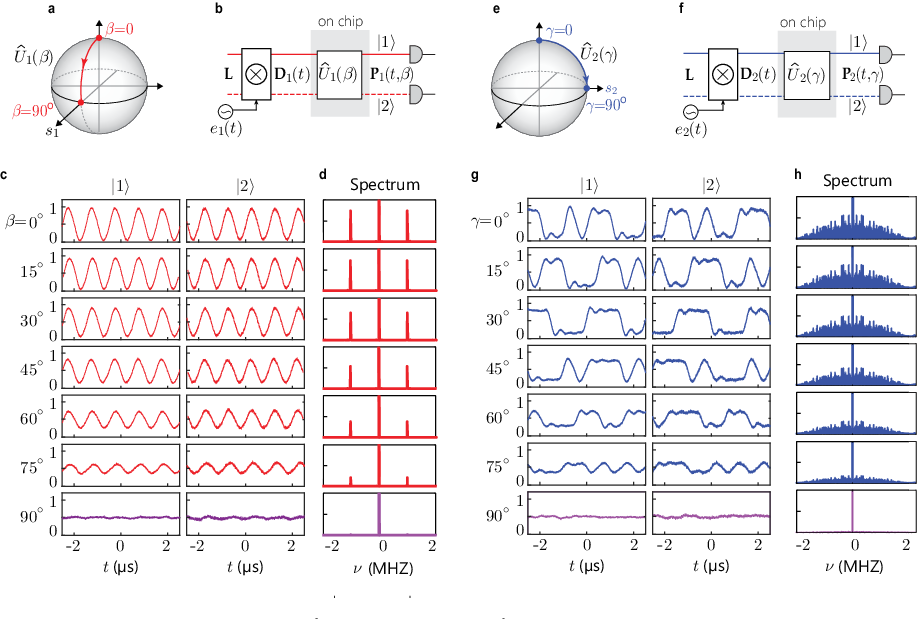}
\caption{\textbf{Stokes-encoding for S-Comm.} (a) The operator $\hat{U}_{1}(\beta)$ rotates the representation of the coherence-modulated bimode $\mathbf{D}_{1}(t)$ by an angle $\beta$ along the highlighted major circle on the PS. (b) Schematic of the setup configuration. (c) Plots of the measured modal weights for channel modes $|1\rangle$ and $|2\rangle$, which are complementary; that is, the sum of the modal-weight time traces throughout is a constant. The transmitted data stream $e_{1}(t)$ is a 1-MHz periodic square wave. (d) Fourier transform of the modal weight for $|1\rangle$; the modal weight of $|2\rangle$ is identical to that for $|1\rangle$, and is not shown here. (e) The operator $\hat{U}_{2}(\gamma)$ rotates the representation of the coherence-modulated bimode $\mathbf{D}_{2}(t)$ by an angle $\gamma$ along the highlighted major circle on the PS. (f) Schematic of the setup configuration. (g) Plots of the measured modal weights for $|1\rangle$ and $|2\rangle$, which are again complementary. The transmitted data stream $e_{2}(t)$ is a 2-Mbps pseudo-random sequence. (h) Fourier transform of the modal weight for $|1\rangle$. All time traces are sampled at a 1-Gsps rate.}
\label{Fig:Security}
\end{figure*}

\vspace{3mm}
\noindent
\textbf{Eliminating temporal amplitude modulation via Stokes-encoding}

\noindent
We first confirm that any temporal modulation associated with the data streams is eliminated from the optical channel after Stokes-encoding. We utilize a periodic rectangular 1~MHz data stream $e_{1}(t)$, eliminate $e_{2}(t)$, and implement at the S-Comm receiver the on-chip unitary $\hat{U}_{1}(\beta)=\left(\!\footnotesize{\begin{array}{cc}\cos\tfrac{\beta}{2}&-\sin\tfrac{\beta}{2}\\\sin\tfrac{\beta}{2}&\cos\tfrac{\beta}{2}\end{array}}\!\right)$ on $\mathbf{D}_{1}(t)$ instead of $\hat{U}_{1}$ to produce the bimode:
\begin{equation}
\mathbf{P}_{1}(t;\beta)=\hat{U}_{1}(\beta)\mathbf{D}_{1}(t)\hat{U}_{1}^{\dagger}(\beta)=\frac{1}{2}
\left(\begin{array}{cc}
1+s_{1}(t)\cos\beta&s_{1}(t)\sin\beta\\
s_{1}(t)\sin\beta&1-s_{1}(t)\cos\beta
\end{array}\right);
\end{equation}
see Methods, On-chip photonic circuits, and Fig.~\ref{Fig:Security}a,b. We plot in Fig.~\ref{Fig:Security}c the measured channel modal weights as we vary $\beta$. At $\beta=0^{\circ}$, we have $\hat{U}_{1}(0)=\hat{\mathbb{I}}_{2}$ and the spectra of the modal weights show prominent side lobes at 1~MHz (Fig.~\ref{Fig:Security}d). Increasing $\beta$ from $0^{\circ}$ to $90^{\circ}$ reduces the modal-weight visibility and thus reduces the spectral side lobes as the representation of $\mathbf{D}_{1}(t)$ moves along the PS in Stokes space from the vertical axis to the equator (Fig.~\ref{Fig:Security}a). At $\beta=90^{\circ}$ we reach the target Stokes-encoding unitary $\hat{U}_{1}(90^{\circ})=\hat{U}_{1}$ (Fig.~\ref{Fig:Theory}d), whereupon the modal-weight modulation is eliminated and the modal spectra are approximately delta functions with no side lobes. Similar results are obtained for a digitized pseudorandom data stream $e_{2}(t)$ at 2~Mbps with $e_{1}(t)$ eliminated and making use of the on-chip unitary $\hat{U}_{2}(\gamma)=\left(\!\footnotesize{\begin{array}{cc}\cos\tfrac{\gamma}{2}&i\sin\tfrac{\gamma}{2}\\i\sin\tfrac{\gamma}{2}&\cos\tfrac{\gamma}{2}\end{array}}\!\right)$; see Fig.~\ref{Fig:Security}e,f. The results in Fig.~\ref{Fig:Security}g,h for $e_{2}(t)$ are similar to those for the periodic signal $e_{1}(t)$ in Fig.~\ref{Fig:Security}c,d, except that the spectra are continuous. We have thus confirmed that either data stream after Stokes-encoding produces optical signals whose modal weights are equal and time-independent.

\begin{figure*}[t!]
\centering
\includegraphics[width=17.7cm]{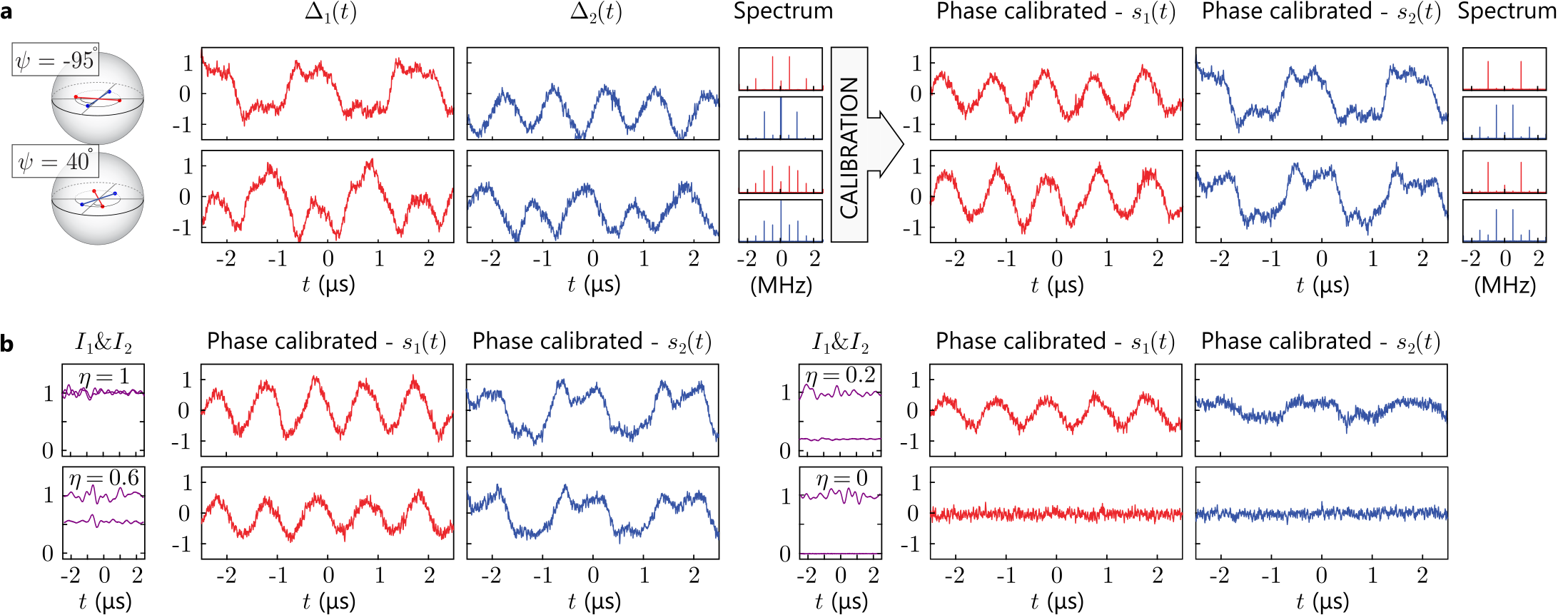}
\caption{\textbf{Impact of optical channel impairments on secure bimodal S-Comm.} (a) Impact of an unknown relative modal phase $\psi$ introduced by the optical channel between the two modes. The data streams $e_{1}(t)$ and $e_{2}(t)$ are 1-MHz and 0.5-MHz periodic signals, respectively. In the first and second columns we plot the raw retrieved differential signals $\Delta_{1}(t)$ and $\Delta_{2}(t)$, in which crosstalk occurs between the encoded data streams due to $\psi$. The third column shows the calculated spectra for the two signals showing that each contains both 1-MHz and 0.5-MHz side lobes, thereby indicating signal crosstalk. The next three columns show the phase-calibrated data streams $s_{1}(t)$ and $s_{2}(t)$ that match the transmitted data streams. The spectrum of $s_{1}(t)$ contains only 1-MHz side lobes, and the spectrum of $s_{2}(t)$ contains only 0.5-MHz side lobes, thereby verifying that the signal crosstalk has been resolved (Supplementary Note~2). The two rows correspond to different instances in time associated with distinct values of $\psi$ yielding distinct rotations of the bimodal representations in the equator plane of the PS depicted on the left. All the time traces are sampled at a 2-Gsps rate. (b) Impact of a relative modal weight $\eta$ introduced by the optical channel between the two modes. The same data streams from (a) are transmitted. We plot results for 4~values of $\eta$: $\eta=1$ (equal modal weights), 0.6, 0.2, and 0~(one mode is blocked). In each case we plot the channel modal amplitudes $I_{1}(t)$ and $I_{2}(t)$ in the same panel on the left (sampled at 125~Msps), along with the phase-calibrated data streams $s_{1}(t)$ and $s_{2}(t)$ in separate panels (sampled at 2~Gsps). No signal crosstalk occurs here. The time traces for $I_{1}(t)$ and $I_{2}(t)$ are sampled at 125~Msps, and all others at 2~Gsps.}
\label{Fig:ChannelPhase}
\end{figure*}

\vspace{3mm}
\noindent
\textbf{Optical channel impairments: Relative modal phases and amplitudes}

\noindent
We proceed to multiplex two independent data streams into the secure bimodal S-Comm scheme and confirm their recovery without crosstalk. Unique channel impairments arise when utilizing structured coherence as an information carrier, chief among which are the unknown time-varying relative amplitudes and phases introduced between the modes in the optical channel. We first examine the impact of an unknown relative phase $\psi$ introduced between modes $|1\rangle$ and $|2\rangle$ arising from unavoidable fluctuations in the SMFs \cite{Ip08OE}. Such a relative phase is modeled by a unitary $\hat{U}(\psi)=\left(\!\footnotesize{\begin{array}{cc}e^{i\psi/2}&0\\0&e^{-i\psi/2}\end{array}}\!\right)$ that transforms $\mathbf{G}$ to $\mathbf{G}'=\hat{U}(\psi)\mathbf{G}\hat{U}^{\dagger}(\psi)$ and yields two new off-diagonal SPs, $s_{1}'(t)$ and $s_{2}'(t)$, which are related to the original SPs $s_{1}(t)$ and $s_{2}(t)$ via the transformation $\left(\!\footnotesize{\begin{array}{c}s_{1}'(t)\\s_{2}'(t)\end{array}}\!\right)=\left(\!\footnotesize{\begin{array}{cc}\cos\psi&\sin\psi\\-\sin\psi&\cos\psi\end{array}}\!\right)\left(\!\footnotesize{\begin{array}{c}s_{1}(t)\\s_{2}(t)\end{array}}\!\right)$. In other words, an unknown relative modal phase $\psi$ mixes the two S-Comm data streams (Supplementary Note~2). We undo this ailment by adding `calibration bits' to each data packet, which we exploit to estimate $\psi$ and undo the unitary $\hat{U}(\psi)$, which is reminiscent of standard approaches utilized in coherent optical communications \cite{Ip08OE}. The raw detected differential signals $\Delta_{1}(t)$ and $\Delta_{2}(t)$ correspond to $s_{1}'(t)$ and $s_{2}'(t)$, respectively, and compensating for the estimated phase $\psi$ then recovers the sent data streams $s_{1}(t)$ and $s_{2}(t)$. We plot an example of results obtained using this procedure in Fig.~\ref{Fig:ChannelPhase}a; see Extended Data Fig.~3 and Supplementary Note~2 for further results.

We next examine the impact of the optical channel introducing different amplitude factors $\eta_{1}$ and $\eta_{2}$ in the power levels of modes $|1\rangle$ and $|2\rangle$, respectively, where $\eta_{1}\neq\eta_{2}$ and $0<\eta_{1},\eta_{2}\leq1$, modeled by the non-unitary transformation $\hat{A}=\left(\!\footnotesize{\begin{array}{cc}\sqrt{\eta_{1}}&0\\0&\sqrt{\eta_{2}}\end{array}}\!\right)$ \cite{Abouraddy26AOP}. We plot in Fig.~\ref{Fig:ChannelPhase}b the differential-detection signals $\Delta_{1}(t)$ and $\Delta_{2}(t)$ obtained from $\mathbf{R}_{1}(t)$ and $\mathbf{R}_{2}(t)$ as we vary the ratio $\eta=\eta_{1}/\eta_{2}$, from $\eta=1$ (equal-amplitude modes at the receiver) to $\eta=0$ (mode $|1\rangle$ is blocked, $\eta_{1}=0$). The imbalance in modal amplitudes reduces the signal level according to the transformation:
\begin{equation}
\mathbf{G}\rightarrow\mathbf{G}'=\hat{A}\mathbf{G}(t)\hat{A}^{\dagger}=\frac{1}{4}\left(\begin{array}{cc}2\eta_{1}&(s_{1}(t)-is_{2}(t))\sqrt{\eta_{1}\eta_{2}}\\(s_{1}(t)+is_{2}(t))\sqrt{\eta_{1}\eta_{2}}&2\eta_{2}\end{array}\right),
\end{equation}
which results in $\Delta_{j}(t)\propto\sqrt{\eta_{1}\eta_{2}}s_{j}(t)$, $j=1,2$; that is, this channel impairment reduces the signal throughput rather than mixing the data streams; see Extended Data Fig.~4 for further results. Equalizing the modal weights via optical amplifiers placed in the channel lifts this impairment. In the experimental results in Fig.~\ref{Fig:ChannelPhase} we made use of data streams $e_{1}(t)$ and $e_{2}(t)$ at different frequencies, which helps elucidate the occurrence and subsequent elimination of channel crosstalk. Moreover, this highlights the physical independence of the two S-Comm channels encoded in the Stokes parameters associated with the \textit{same} off-diagonal element of the coherence matrix, which not only encode independent data streams but can also accommodate different data rates.

\vspace{3mm}
\noindent
\textbf{Security and stability of S-Comm}

\begin{figure*}[t!]
\centering
\includegraphics[width=16.5cm]{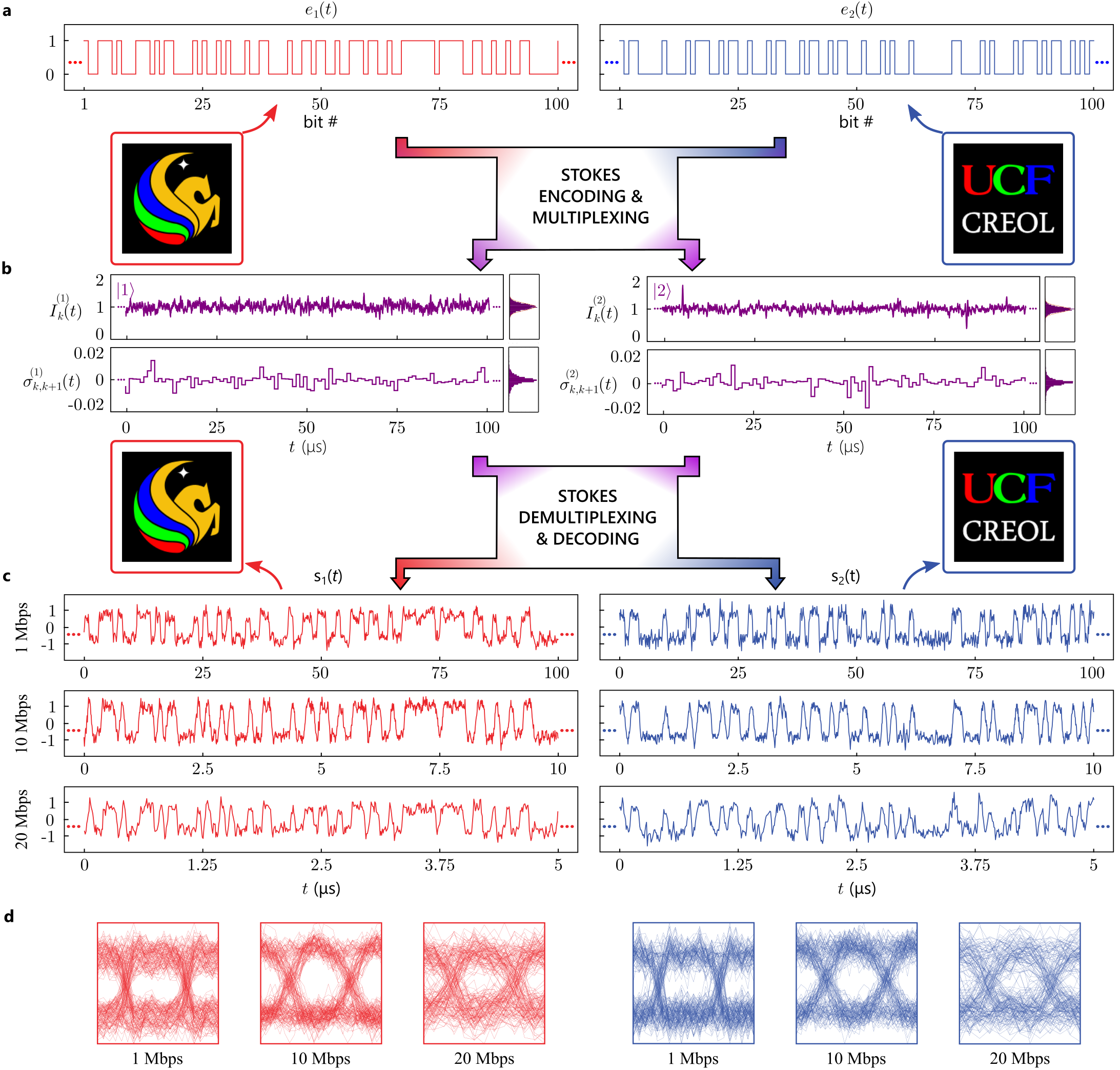}
\caption{\textbf{Data transmission using secure bimodal S-Comm.} (a) A 100-bit segment extracted from a digitized data packet corresponding to $e_{1}(t)$ is shown on the left and similarly for $e_{2}(t)$ on the right. The data streams are associated with the two color images shown (the Pegasus and UCF/CREOL images). (b) Plots of the modal power $I^{(j)}_{k}(t)$ acquired at 50~Msps sampling rate and the covariance $\sigma_{k,k+1}^{(j)}$ between adjacent bits, where $j=1,2$ and $k$ identifies the bit. The small rotated panels to the right show probability density functions of these quantities; see Extended Data Fig.~5 for fitted theortetical curves. (c) Phase-calibrated recovered data streams $s_{1}(t)$ and $s_{2}(t)$ corresponding to the bit sequences in (a). The rows correspond to different data rates: 1, 10, and 20~Mbps (sampled at 50, 125, and 125~Msps, respectively). (d) Eye diagrams associated with the three data rates in (c).}
\label{Fig:Transmission}
\end{figure*}

\noindent
We proceed to test the transmission and recovery of two independent data streams over the optical channel. For this purpose we first select the two $156\times156$~pixel images depicted in Fig.~\ref{Fig:Transmission}. Each image file of $\approx8$~kB is segmented into 1760-bit data packets including 4~calibration bits appended to the payloads for relative modal-phase calibration (Methods; Image transmission). We plot in Fig.~\ref{Fig:Transmission}a two 100-bit sections from two data packets, one associated with the data stream $e_{1}(t)$ and the other with $e_{2}(t)$, both of which occupy a 100-$\upmu$s interval at a data rate of 1~Mbps. The two data streams are then Stokes-encoded and multiplexed before transmission over two SMF links. We plot in Fig.~\ref{Fig:Transmission}b the measured channel modal power in the SMFs over the 100-$\upmu$s duration associated with the bit segments in Fig.~\ref{Fig:Transmission}a. The security of S-Comm arises from the unavailability of the identity of the transmitted bits (Fig.~\ref{Fig:Transmission}a) to an eavesdropper having access to one channel mode (Fig.~\ref{Fig:Transmission}b), which we corroborate by examining the statistics of the channel instantaneous power $I_{k}^{(j)}(t)$ and the covariance between neighboring bits $\sigma_{k,k+1}^{(j)}$; here $j=1,2$ is the channel mode index and $k$ identifies the bit in the data stream (Methods, Statistical analysis). The instantaneous power $I_{k}^{(j)}(t)$ in both channels fluctuate about a fixed average (normalized here to unity) with Gaussian statistics and no trace of the underlying 100~bits that are encoded in the off-diagonal element of $\mathbf{G}$; see Extended Data Fig.~5 and Extended Data Table~$\mathrm{I}$.

An eavesdropper may attempt to extract information by examining correlations between neighboring bits. It is well-known that the probability density function of the product of two statistically independent zero-mean Gaussian random variables has a Bessel-$K_{0}$ distribution, where $K_{0}$ is the zeroth-order modified Bessel function of the second kind (Methods, Statistical analysis). We plot in Fig.~\ref{Fig:Transmission}b the covariance $\sigma_{k,k+1}^{(j)}=\tfrac{1}{T}\int_{T}\!dt\,\{I_{k}^{(j)}(t)-I_{k}^{(j)}\}\{I_{k+1}^{(j)}(t)-I_{k+1}^{(j)}\}$ obtained from the measured channel modal weights in Fig.~\ref{Fig:Transmission}b, whose probability density is fitted to a Bessel-$K_{0}$ distribution; see Extended Data Fig.~5 and Extended Data Table~$\mathrm{I}$. This confirms that the stretches of the channel signals associated with neighboring bits are uncorrelated. An eavesdropper with access to one mode in the channel cannot retrieve information from monitoring changes in the average optical power or through cross-correlating the mode with itself. Only access to the pair of modes and performing joint measurements retrieves the data. We have theoretically analyzed elsewhere \cite{Abouraddy26BimodalNoiseAnalysis} the noise statistics of the channel modal weights and the recovered signals in bimodal S-Comm.

We plot both retrieved phase-calibrated data streams $s_{1}(t)$ and $s_{2}(t)$in Fig.~\ref{Fig:Transmission}c with no detected bit errors. We repeated the experiment for higher data rates of 10~Mbps and 20~Mbps with similar results, and the associated eye diagrams are plotted in Fig.~\ref{Fig:Transmission}d (Methods, Image transmission). The eye diagram remains open up to 10~Mbps but starts to close at 20~Mbps. Our data rate is limited here solely by the laser linewidth (Supplementary Note~1). Increasing the S-Comm data rates requires controllably increasing the source linewidth as discussed below.

Finally, reliance on the statistical fluctuations in structured coherence as a resource for optical communications in addition to the need for channel relative modal-phase calibration with no shared optical reference signal may give rise to concerns regarding the long-term stability of an S-Comm system. To verify the stability of S-Comm, we test data transfer for an extended duration by transmitting a movie over each S-Comm channel in a continuous repeat cycle (Methods, Video transmission). We carry out three such experiments. In the first experiment, we transmit one video over the $s_{1}$-channel at data rates of 2~Mbps and 10~Mbps (Extended Data Fig.~7); in the second experiment we transmit one video over the $s_{2}$-channel at data rates of 2~Mbps and 10~Mbps (Extended Data Fig.8); and in the third experiment we transmit two movies simultaneously over the $s_{1}$ and $s_{2}$ channels at 2~Mbps(Extended Data Fig.~9). In all three cases, the videos are recovered while maintaining the average modal weights constant in the optical channel; see Supplementary Video1, Video2, and Video3, and Methods (Video transmission) for details.

The video transmission is asynchronous with no clock shared between the S-Comm transmitter and receiver. After phase calibration (Supplementary Note~2) and signal conditioning (Supplementary Note~3), we do not employ any error correction -- all Supplementary Videos are the raw recovered S-Comm data streams. The bit-error rate (BER) for each experiment is provided in Supplementary Tables~1 and~2. We note that when a single video transmitted at 2~Mbps or 10~Mbps, whether over the $s_{1}$ or $s_{2}$ channels, no errors are detected. However, the BER increases when two videos are transmitted simultaneously. This can be explained by the drop in signal-to-noise ratio associated with combining multiple S-Comm data streams as predicted in Ref.~\cite{Abouraddy26BimodalNoiseAnalysis}. It is expected that employing conventional error correction schemes can reduce the BER. The upper limit on the data rate is set by the ratio $M$ between the bit duration and the source coherence time. We showed in Ref.~\cite{Abouraddy26BimodalNoiseAnalysis} that the signal-to-noise ratio increases linearly with $M$; that is, time-averaging over multiple source coherence lengths reduces the impact of random signal fluctuations. The spectral bandwidth of the laser diode used here is $\sim200$~MHz, with a complex spectral structure (Supplementary Note~1). part of which is due to spectral mode-hopping. Although nominally $M=10$ at a 20-Mbps data rate, we expect that $M$ is effectively lower because of spectral mode-hopping. We expect that engineering a laser source with stable spectrum produced through random-phase modulation will further increase in the signal-to-noise ratio \cite{Abouraddy26BimodalNoiseAnalysis} and allow for a higher S-Comm data transmission rate for the same source spectral linewidth. 

\section*{Discussion and Outlook}

Noise and random fluctuations are generally regarded as impediments to high-fidelity sensing, measurement, control, and communication. Yet randomness can also be a useful resource, and controlled fluctuations have been exploited to enhance weak-signal detection through stochastic resonance \cite{Gammaitoni98RMP}, linearize and improve the performance of quantizers through dithering \cite{Widrow10Book}, enhance coherence and synchronization in nonlinear systems \cite{Casado97PLA}, and suppress speckle through the use of partially coherent light \cite{Goodman07Book}. These examples illustrate a broader principle: fluctuations that are detrimental when viewed simply as noise can become beneficial when their statistical properties are deliberately harnessed. In optical communications, this raises the intriguing possibility of exploiting as a resource the intrinsic fluctuations of partially coherent light whose origins are traced ultimately to quantum fluctuations in the optical field. In this context, we have shown here that partial coherence opens a new pathway to secure information transfer. Our demonstration here is an example of the `coherence advantage', which refers to applications in which tuning the degree of coherence of light provides a performance enhancement \cite{Abouraddy26OPN}.

By contrast to the time-tested conventional treatments of optical coherence \cite{Zernicke} that are typically restricted to freely propagating continuous fields \cite{Gbur10PO,Korotkova20PO}, S-Comm makes use of `structured coherence' \cite{Abouraddy26AOP}, partially coherent light spanned by a finite number of modes \cite{Miller19AOP}. Indeed, discretization of the field in terms of modes is a prerequisite for harnessing structured coherence in optical communications and information processing. Besides employing conventional optical communications devices in our experiment (modulators, fiber couplers, amplifiers, detectors, etc.), we also leverage the rapid experimental progress in on-chip processing of structured coherence \cite{Hashemi26APLP,Hashemi26LPR3modes,Hashemi26arxiv4Modes,Hashemi26OL,roques2024Light,Mor26NP}, which provides the requisite scalability and interferometric stability over a large network of unitary transformations. Crucially, we have realized two desiderata for multiplexing in communications: (1) the multiplexer and demultiplexer are fixed devices that do not require implementing any changes during a bit or from bit to bit---including the on-chip circuits comprising static networks of MZIs that implement fixed unitary transformations on the optical field; and (2) the demultiplexer is simply the multiplexer operated in reverse (Extended data Fig.~2) \cite{Abouraddy26JOSAA1}. Together, these features indicate the potential for seamlessly integrating S-Comm into existing communication networks.

The security provided by S-Comm is not the only advantage that accrues from utilizing structured coherence. Another advantage is the potential increase in the number of communications channels established over $N_{\mathrm{f}}$~modes \cite{Nardi22OL}. Indeed, S-Comm enables establishing $N_{\mathrm{f}}^{2}$~communications channels over $N_{\mathrm{f}}$~optical modes \cite{Abouraddy26HSorthogonality}: $N_{\mathrm{f}}(N_{\mathrm{f}}-1)$ of these channels are `secure' and associated with the off-diagonal elements of $\mathbf{G}$, while the remaining $N_{\mathrm{f}}$~channels associated with the diagonal elements of $\mathbf{G}$ are conventional `public' channels \cite{Abouraddy26JOSAA2}. We have implemented here the secure S-Comm channels for bimodal fields, and one may of course add two more data streams encoded in the channel modal power levels \cite{Abouraddy26JOSAA1,Abouraddy26JOSAA2}. Crucially, the bimodal S-Comm transmitter and receiver comprising the realization of Clifford unitaries implemented here are the building blocks for higher-dimensional S-Comm systems, where they are repeated as a unit cell for each pair of modes \cite{Abouraddy26JOSAA2}.

The results reported here suggest several directions for further investigation. First, pursuing optical sources with engineered spectral linewidth and noise characteristics is required for higher data rates. Second, increasing the number of modes $N_{\mathrm{f}}$ helps rapidly increase the number of multiplexed data streams; indeed, even adding one mode to the two modes used here to reach $N_{\mathrm{f}}=3$ yields $N_{\mathrm{f}}^{2}=9$ multiplexed S-Comm data streams -- 6~of which are secure and 3~are public. Scalable integrated photonics platforms \cite{Capmany20Book} are crucial in this case to maintain the requisite interferometric stability over a large network of unitary transformations \cite{Abouraddy26JOSAA2}. Third, the impact of propagation distance needs to be determined by examining the impact of various optical channel impairments, along with the impact of the signal-to-noise ratio on the bit-error rate in S-Comm in comparison to C-Comm systems \cite{Abouraddy26BimodalNoiseAnalysis}. Finally, more research is needed to determine the security limit of S-Comm. For example, all higher statistical moments are determined by the mean and variance for strict Gaussian statistics, so that deviation from Gaussianity may open a loophole for higher-order correlations to leak information about the bits to an eavesdropper.

\vspace{4mm}
\noindent
\textbf{Acknowledgments}

\noindent
We thank F. G. Vanani and A. Fardoost for fruitful conversations, G. Li for loan of equipment, L. F. Q. Reyes and S. Nigohosian for helping with fiber re-spooling, and B. Turo for assistance. The two video files used in this study are available open-access and free to use at:

https://pixabay.com/videos/horses-animals-run-wildlife-206140/

https://pixabay.com/videos/cabriolet-car-bmw-convertible-2029/

\noindent
under the Pixabay Content License

\vspace{4mm}
\noindent
\textbf{Funding}

\noindent
This work was funded by the U.S. Office of Naval Research (ONR) under MURI project N00014-20-1-2789. 

\noindent
\textbf{Contributions}

\noindent
The S-Comm concept was developed by A.F.A. The experimental system was designed by A.S. and A.F.A. The measurements were carried out and the data analyzed by A.S. with assistance from A.H. and M.B. The on-chip layout was designed and operated by A.H. The FPGA was programmed by M.B. The research was supervised by A.B.R., B.E.A.S., and A.F.A. The manuscript was written by A.F.A. with inputs from all co-authors.

\bibliography{diffraction.bib}

@ARTICLE{Waller12NP,
  AUTHOR =       {L. Waller and G. Situ and J. W. Fleischer},
  TITLE =        {Phase-space measurement and coherence
synthesis of optical beams},
  JOURNAL =      {Nat. Photon.},
  YEAR =         {2012},
  volume =       {6},
  pages =        {474-479},
}

@BOOK{Wolf07Book,
  AUTHOR =       {E. Wolf},
  TITLE =        {Introduction to the Theory of Coherence and Polarization of Light},
  PUBLISHER =    {Cambridge Univ. Press},
  YEAR =         {2007},
  address =      {Cambridge}
}

@BOOK{Goodman07Book,
  AUTHOR =       {J. W. Goodman},
  TITLE =        {Speckle Phenomena in Optics},
  PUBLISHER =    {Roberts and Company Publishers},
  YEAR =         {2007},
  address =      {Colorado}
}

@ARTICLE{Nardi22OL,
  AUTHOR =       {A. Nardi and S. Divitt and M. Rossi and F. Tebbenjohanns and A. Militaru and M. Frimmer and L. Novotny},
  TITLE =        {Encoding information in the mutual coherence of spatially separated light beams},
  JOURNAL =      {Opt. Lett.},
  YEAR =         {2022},
  volume =       {47},
  pages =        {4588-4591},
}

@ARTICLE{Harling24PRA,
  title = {Locked entropy in partially coherent optical fields},
  author = {M. Harling and V. A. Kelkar and K. C. Toussaint and A. F. Abouraddy},
  journal = {Phys. Rev. A},
  volume = {109},
  pages = {L021501},
  year = {2024},
}

@article{Harling24PRA2,
  title = {Isoentropic partially coherent optical fields that cannot be interconverted unitarily},
  author = {M. Harling and V. A. Kelkar and K. C. Toussaint and A. F. Abouraddy},
  journal = {Phys. Rev. A},
  volume = {110},
  issue = {1},
  pages = {013505},
  numpages = {11},
  year = {2024},
  month = {Jul},
  publisher = {American Physical Society},
}

@article{roques2024Light,
  title={Measuring, processing, and generating partially coherent light with self-configuring optics},
  author={C. Roques-Carmes and S. Fan and D. Miller},
  journal={Light Sci. Appl.},
  year={2024},
  volume =       {13},
  pages =        {260},
}

@ARTICLE{Bogaerts20Nature,
  AUTHOR =       {W. Bogaerts and D. P{\'e}rez and J. Capmany and D. A. B. Miller and J. Poon and D. Englund and F. Morichetti and A. Melloni},
  TITLE =        {Programmable photonic circuits},
  JOURNAL =      {Nature},
  YEAR =         {2020},
  volume =       {586},
  pages =        {207–216},
}

@ARTICLE{Miller19AOP,
  AUTHOR =       {D. A. B. Miller},
  TITLE =        {Waves, modes, communications, and optics: a tutorial},
  JOURNAL =      {Adv. Opt. Photon.},
  YEAR =         {2019},
  volume =       {11},
  pages =        {679-825},
}

@ARTICLE{Willner15AOP,
  AUTHOR =       {A. E. Willner and H. Huang and Y. Yan and Y. Ren and N. Ahmed and G. Xie and C. Bao and L. Li and Y. Cao and Z. Zhao and J. Wang and M. P. J. Lavery and M. Tur and S. Ramachandran and A. F. Molisch and N. Ashrafi and S. Ashrafi},
  TITLE =        {Optical communications using orbital angular momentum beams},
  JOURNAL =      {Adv. Opt. Photon.},
  YEAR =         {2015},
  volume =       {7},
  pages =        {66-106},
}

@ARTICLE{Zernicke,
  AUTHOR =       {F. Zernicke},
  TITLE =        {The concept of the degree of coherence and its application to optical problems},
  JOURNAL =      {Physica},
  YEAR =         {1938},
  volume =       {5},
  pages =        {785-795},
}

@ARTICLE{Harling25APLP,
  AUTHOR =       {M. Harling and C. Stevenson and K. C. Toussaint and A. F. Abouraddy},
  TITLE =        {Optical communications through highly scattering channels using the coherence-rank},
  JOURNAL =      {APL Photonics},
  YEAR =         {2025},
  volume =       {10},
  pages =        {076116},
}

@ARTICLE{Gamo64PO,
  AUTHOR =       {H. Gamo},
  TITLE =        {Matrix treatment of partial coherence},
  JOURNAL =      {Prog. Opt.},
  YEAR =         {1964},
  volume =       {3},
  pages =        {187-332},
}

@book{Saleh25book,
  AUTHOR =       {B. E. A. Saleh},
  TITLE =        {Quantum Photonics: Bimodes, Qubits, and Biphotons},
  YEAR =         {2025},
  publisher =    {Springer},
  address =      {},
}

@ARTICLE{Abouraddy19Optica,
  AUTHOR =       {A. F. Abouraddy and A. Dogariu and B. E. A. Saleh},
  TITLE =        {Comment on `Polarization coherence theorem'},
  JOURNAL =      {Optica},
  YEAR =         {2019},
  volume =       {6},
  pages =        {829-830},
}

@ARTICLE{Miller25Optica,
  AUTHOR =       {D. A. B. Miller and C. Roques-Carmes and C. G. Valdez and A. R. Kroo and M. Vlk and S. Fan and O. Solgaard},
  TITLE =        {Universal programmable and self-configuring optical filter},
  JOURNAL =      {Optica},
  YEAR =         {2025},
  volume =       {12},
  pages =        {1417-1426},
}

@ARTICLE{Dong24Nature,
  AUTHOR =       {B. Dong and F. Br{\"u}ckerhoff-Pl{\"u}ckelmann and L. Meyer and J. Dijkstra and I. Bente and D. Wendland and A. Varri and S. Aggarwal and N. Farmakidis and M. Wang and G. Yang and J. S. Lee and Y. He and E. Gooskens and D.-L. Kwong and P. Bienstman and W. H. P. Pernice and H. Bhaskaran},
  TITLE =        {Partial coherence enhances parallelized photonic computing},
  JOURNAL =      {Nature},
  YEAR =         {2024},
  volume =       {632},
  pages =        {55-62},
}

@ARTICLE{Mandel65RMP,
  AUTHOR =       {L. Mandel and E. Wolf},
  TITLE =        {Coherence properties of optical fields},
  JOURNAL =      {Rev. Mod. Phys.},
  YEAR =         {1965},
  volume =       {37},
  pages =        {231-287},
}

@ARTICLE{Liu25LPR,
  AUTHOR =       {X. Liu and X. Li and S. A. Ponomarenko and F. Wang and X. Peng and Y. Cai and C. Liang},
  TITLE =        {Unlocking secure optical multiplexing with spatially incoherent light},
  JOURNAL =      {Laser Photon. Rev.},
  YEAR =         {2025},
  volume =       {19},
  pages =        {2401534},
}

@ARTICLE{Gbur10PO,
  AUTHOR =       {G. Gbur and T. D. Visser},
  TITLE =        {The structure of partially coherent fields},
  JOURNAL =      {Prog. Opt.},
  YEAR =         {2010},
  volume =       {55},
  pages =        {285-341},
}

@ARTICLE{Korotkova20PO,
  AUTHOR =       {O. Korotkova and G. Gbur},
  TITLE =        {Applications of optical coherence theory},
  JOURNAL =      {Prog. Opt.},
  YEAR =         {2020},
  volume =       {65},
  pages =        {43-104},
}

@Book{Capmany20Book,
  AUTHOR =       {J. Capmany and D. P{\'e}rez},
  TITLE =        {Programmable Integrated Photonics},
  Publisher =    {Oxford Univ. Press},
  YEAR =         {2020},
  address =      {Oxford},
}

@ARTICLE{Abouraddy26AOP,
  AUTHOR =       {A. F. Abouraddy and B. E. A. Saleh},
  TITLE =        {Structured coherence: {A} modern perspective on optical coherence as a resource},
  JOURNAL =      {Adv. Opt. Photon.},
  YEAR =         {2026},
  volume =       {18},
  pages =        {775-895},
}

@ARTICLE{Abouraddy26OPN,
  AUTHOR =       {A. F. Abouraddy and M. Harling and A. Shiri and K. C. Toussaint},
  TITLE =        {Taking advantage of structured coherence},
  JOURNAL =      {Opt. Photon. News},
  YEAR =         {2026},
  volume =       {37},
  issue =        {7},
  pages =        {26-33},
}

@ARTICLE{Abouraddy26JOSAA2,
  AUTHOR =       {A. F. Abouraddy and B. E. A. Saleh},
  TITLE =        {Towards dense optical communications with partially coherent light: {II. M}ultimode {S}tokes communications},
  JOURNAL =      {arXiv},
  YEAR =         {2026:2611.15715},
  volume =       {},
  pages =        {},
}

@ARTICLE{Abouraddy26JOSAA1,
  AUTHOR =       {A. F. Abouraddy and B. E. A. Saleh},
  TITLE =        {Towards dense optical communications with partially coherent light: {I. B}imodal {S}tokes communications},
  JOURNAL =      {arXivarXiv:2611.15701},
  YEAR =         {2026},
  volume =       {},
  pages =        {},
}

@ARTICLE{Richardson13NP,
  AUTHOR =       {D. J. Richardson and J. M. Fini and L. E. Nelson},
  TITLE =        {Space-division multiplexing in optical fibers},
  JOURNAL =      {Nat. Photon.},
  YEAR =         {2013},
  volume =       {7},
  pages =        {354-362},
}

@article{Hashemi26APLP,
  title={Programmable on-chip synthesis and reconstruction of partially coherent two-mode optical fields},
  author={Hashemi, Amin and Shiri, Abbas and Saleh, Bahaa EA and Blanco-Redondo, Andrea and Abouraddy, Ayman F},
  journal={APL Photonics},
  volume={11},
  number={7},
  year={2026},
  publisher={AIP Publishing}
}

@ARTICLE{Hashemi26arxiv4Modes,
  AUTHOR =       {A. Hashemi and A. Shiri and B. E. A. Saleh and A. Blanco-Redondo and A. F. Abouraddy},
  TITLE =        {On-chip control of the coherence matrix of four-mode partially coherent light: rank, entropy, and modal Stokes parameters},
  JOURNAL =      {arXiv:2601.18797},
  YEAR =         {2026},
  volume =       {},
  pages =        {},
}

@ARTICLE{Hashemi26OL,
  AUTHOR =       {A. Hashemi and A. Shiri and B. E. A. Saleh and A. Blanco-Redondo and A. F. Abouraddy},
  TITLE =        {Single-shot on-chip measurement of the modal Stokes parameters},
  JOURNAL =      {Opt. Lett.},
  YEAR =         {2026},
  volume =       {51},
  pages =        {3489-3492},
}

@ARTICLE{Hashemi26LPR3modes,
  AUTHOR =       {A. Hashemi and A. Shiri and B. E. A. Saleh and A. Blanco-Redondo and A. F. Abouraddy},
  TITLE =        {On-chip measurement of the {S}tokes-{G}ell-{M}ann parameters for three-mode partially coherent light},
  JOURNAL =      {arXiv:2606.12233},
  YEAR =         {2026},
  volume =       {},
  pages =        {},
}

@article{Mor26NP,
  title={Automatic on-chip separation of partially coherent light into its mutually incoherent components},
  author={Mor, Paul-Alexis and Kroo, Anne R and Valdez, Carson G and {\v{S}}imi{\'c}, Marko and Karnieli, Aviv and Cavicchioli, Gabriele and Sun, Zhanghao and Grimaldi, Vittorio and Fan, Shanhui and Solgaard, Olav and others},
  journal={Nature Photonics},
  pages={1--7},
  year={2026},
  publisher={Nature Publishing Group UK, London}
}

@ARTICLE{Ip07JLT,
  AUTHOR =       {E. Ip and J. M. Kahn},
  TITLE =        {Digital equalization of chromatic dispersion and polarization mode dispersion},
  JOURNAL =      {J. Lightwave Technol.},
  YEAR =         {2007},
  volume =       {25},
  pages =        {2033-2043},
}

@ARTICLE{Brackett90IEEEJSAC,
  AUTHOR =       {C. A. Brackett},
  TITLE =        {Dense wavelength division multiplexing networks: {P}rinciples and applications},
  JOURNAL =      {IEEE J. Sel. Areas Commun.},
  YEAR =         {1990},
  volume =       {8},
  pages =        {948-964},
}

@Book{Agrawal21Book,
  AUTHOR =       {G. P. Agrawal},
  TITLE =        {Fiber-Optic Communication Systems},
  Publisher =    {John Wiley \& Sons},
  YEAR =         {2021},
  address =      {Hoboken, New Jersey},
}

@incollection{Winzer13chapter,
  author      = "P. J. Winzer and R. Ryf and S. Randel",
  title       = "Spatial multiplexing using multiple-input multiple-output signal processing",
  editor      = "I. P. Kaminow and T. Li and A. E. Willner",
  booktitle   = "Optical Fiber Telecommunications {VI-B}: Systems and Networks",
  publisher   = "Academic Press/Elsevier",
  address     = "",
  year        = 2013,
  pages       = "",
}

@ARTICLE{Abouraddy26OL,
  AUTHOR =       {A. F. Abouraddy and B. E. A. Saleh},
  TITLE =        {Optical cross-purity},
  JOURNAL =      {Opt. Lett.},
  YEAR =         {2026},
  volume =       {51},
  pages =        {833-836},
}

@ARTICLE{Kimura03PLA,
  AUTHOR =       {G. Kimura},
  TITLE =        {The {B}loch vector for {$N$}-level systems},
  JOURNAL =      {Phys. Lett. A},
  YEAR =         {2003},
  volume =       {314},
  pages =        {339-349},
}

@ARTICLE{Bertlmann08JPA,
  AUTHOR =       {R. A. Bertlmann and P. Krammer},
  TITLE =        {Bloch vectors for qudits},
  JOURNAL =      {J. Phys. A: Math. Theor.},
  YEAR =         {2008},
  volume =       {41},
  pages =        {235303},
}

@ARTICLE{Hashemi26Diagonalization,
  AUTHOR =       {A. Hashemi and A. Shiri and B. E. A. Saleh and A. Blanco-Redondo and A. F. Abouraddy},
  TITLE =        {Diagonalizing an optical coherence matrix via on-chip {S}tokes tomography},
  JOURNAL =      {arXiv:2608.22372},
  YEAR =         {2026},
  volume =       {},
  pages =        {},
}

@ARTICLE{Schwinger60PNAS,
  AUTHOR =       {J. Schwinger},
  TITLE =        {Unitary operator bases},
  JOURNAL =      {Proc. Natl. Acad. Sci.},
  YEAR =         {1960},
  volume =       {46},
  pages =        {570-579},
}

@ARTICLE{Hioe81PRL,
  AUTHOR =       {F. T. Hioe and J. H. Eberly},
  TITLE =        {{$N$}-Level coherence vector and higher conservation laws in quantum optics and quantum mechanics},
  JOURNAL =      {Phys. Rev. Lett.},
  YEAR =         {1981},
  volume =       {47},
  pages =        {838-841},
}

@ARTICLE{Siewert22JPC,
  AUTHOR =       {J. Siewert},
  TITLE =        {On orthogonal bases in the {H}ilbert-{S}chmidt space of matrices},
  JOURNAL =      {J. Phys. Commun.},
  YEAR =         {2022},
  volume =       {6},
  pages =        {055014},
}

@ARTICLE{Cuomo93PRL,
  AUTHOR =       {K. M. Cuomo and A. V. Oppenheim},
  TITLE =        {Circuit implementation of synchronized chaos with applications to communications},
  JOURNAL =      {Phys. Rev. Lett.},
  YEAR =         {1993},
  volume =       {71},
  pages =        {65-68},
}

@Book{Lau03Book,
  AUTHOR =       {F. C. M. Lau and C. K. Tse},
  TITLE =        {Chaos-Based Digital Communication Systems: Operating Principles, Analysis Methods, and Performance Evaluation},
  PUBLISHER =    {Springer},
  YEAR =         {2003},
}

@ARTICLE{Abouraddy26HSorthogonality,
  AUTHOR =       {A. F. Abouraddy and B. E. A. Saleh},
  TITLE =        {Hilbert-{S}chmidt  orthogonality for optical Stokes communications},
  JOURNAL =      {arxiv},
  YEAR =         {2026},
  volume =       {},
  pages =        {},
}

@ARTICLE{Fouli07IEEEMag,
  AUTHOR =       {K. Fouli and M. Maier},
  TITLE =        {{OCDMA} and optical coding: {P}rinciples, applications, and challenges},
  JOURNAL =      {IEEE Commun. Mag.},
  YEAR =         {2007},
  volume =       {45},
  issue =        {8},
  pages =        {27-34},
}

@ARTICLE{Gisin02RMP,
  AUTHOR =       {N. Gisin and G. Ribordy and W. Tittel and H. Zbinden},
  TITLE =        {Quantum cryptography},
  JOURNAL =      {Rev. Mod. Phys.},
  YEAR =         {2002},
  volume =       {74},
  pages =        {145-195},
}

@ARTICLE{Luo23Light,
  AUTHOR =       {W. Luo and L. Cao and Y. Shi and L. Wan and H. Zhang and S. Li and G. Chen and Y. Li and S. Li and Y. Wang and S. Sun and M. F. Karim and H. Cai and L. C. Kwek and A. Q. Liu},
  TITLE =        {Recent progress in quantum photonic chips for quantum communication and internet},
  JOURNAL =      {Light Sci. Appl.},
  YEAR =         {2023},
  volume =       {12},
  pages =        {175},
}

@ARTICLE{Pirandola20AOP,
  AUTHOR =       {S. Pirandola and U. L. Andersen and L. Banchi and M. Berta and D. Bunandar and R. Colbeck and D. Englund and T. Gehring and C. Lupo and C. Ottaviani and J. L. Pereira and M. Razavi and J. S. Shaari and M. Tomamichel and V. C. Usenko and G. Vallone and P. Villoresi and P. Wallden},
  TITLE =        {Advances in quantum cryptography},
  JOURNAL =      {Adv. Opt. Photon.},
  YEAR =         {2020},
  volume =       {12},
  pages =        {1012-1236},
}

@ARTICLE{Xu20RMP,
  AUTHOR =       {F. Xu and X. Ma and Q. Zhang and H.-K. Lo and J.-W. Pan},
  TITLE =        {Secure quantum key distribution with realistic devices},
  JOURNAL =      {Rev. Mod. Phys.},
  YEAR =         {2020},
  volume =       {92},
  pages =        {025002},
}

@ARTICLE{Azuma23RMP,
  AUTHOR =       {K. Azuma and S. E. Economou and D. Elkouss and P. Hilaire and L. Jiang and H.-K. Lo and I. Tzitrin},
  TITLE =        {Quantum repeaters: {F}rom quantum networks to the quantum internet},
  JOURNAL =      {Rev. Mod. Phys.},
  YEAR =         {2023},
  volume =       {95},
  pages =        {045006},
}

@ARTICLE{Ekert91PRL,
  AUTHOR =       {A. K. Ekert},
  TITLE =        {Quantum cryptography based on {B}ell's theorem},
  JOURNAL =      {Phys. Rev. Lett.},
  YEAR =         {1991},
  volume =       {661-663},
  pages =        {67},
}

@ARTICLE{Bennett92PRL,
  AUTHOR =       {C. H. Bennett},
  TITLE =        {Quantum cryptography using any two nonorthogonal states},
  JOURNAL =      {Phys. Rev. Lett.},
  YEAR =         {1992},
  volume =       {68},
  pages =        {3121-3124},
}

@ARTICLE{Ip08OE,
  AUTHOR =       {E. Ip and A. P. T. Lau and D. J. F. Barros and J. M. Kahn},
  TITLE =        {Coherent detection in optical fiber systems},
  JOURNAL =      {Opt. Express},
  YEAR =         {2008},
  volume =       {16},
  pages =        {753-791},
}

@BOOK{Mollin03Book,
  AUTHOR =       {R. A. Mollin},
  TITLE =        {{RSA} and Public-Key Cryptography},
  PUBLISHER =    {Chapman \& Hall/CRC},
  YEAR =         {2003},
  address =      {Boca Raton},
}

@ARTICLE{Brooks85JLT,
  AUTHOR =       {J. Brooks and R. Wentworth and R. Youngquist and M. Tur and B. Kim and H. Shaw},
  TITLE =        {Coherence multiplexing of fiber-optic
interferometric sensors},
  JOURNAL =      {J. Light. Technol.},
  YEAR =         {1985},
  volume =       {3},
  pages =        {1062-1072},
}

@ARTICLE{Goedgebuer87IEEEJQE,
  AUTHOR =       {J. P. Goedgebuer and H. Porte and A. Hamel},
  TITLE =        {Electrooptic modulation of multilongitudinal mode laser diodes: {D}emonstration at 850~nm with simultaneous data transmission by coherence multiplexing},
  JOURNAL =      {IEEE J. Quant. Electron.},
  YEAR =         {1987},
  volume =       {23},
  pages =        {1135-1144},
}

@ARTICLE{Griffin95JLT,
  AUTHOR =       {R. A. Griffin and D. D. Sampson and D. A. Jackson},
  TITLE =        {Coherence coding for photonic code-division multiple access networks},
  JOURNAL =      {J. Light. Technol.},
  YEAR =         {1995},
  volume =       {13},
  pages =        {1826-1837},
}

@ARTICLE{Gammaitoni98RMP,
  AUTHOR =       {L. Gammaitoni and P. Hänggi and P. Jung and F. Marchesoni},
  TITLE =        {Stochastic resonance},
  JOURNAL =      {Rev. Mod. Phys.},
  YEAR =         {1998},
  volume =       {70},
  pages =        {223-},
}

@book{Widrow10Book,
  author    = {B. Widrow and I. Koll{\'a}r},
  title     = {Quantization Noise: Roundoff Error in Digital Computation, Signal Processing, Control, and Communications},
  publisher = {Cambridge Univ. Press},
  year      = {2010},
}

@ARTICLE{Casado97PLA,
  AUTHOR =       {J. M. Casado},
  TITLE =        {Noise-induced coherence in an excitable system},
  JOURNAL =      {Phys. Lett. A},
  YEAR =         {1997},
  volume =       {235},
  pages =        {489-492},
}

@ARTICLE{Abouraddy26BimodalNoiseAnalysis,
  AUTHOR =       {A. F. Abouraddy and B. E. A. Saleh},
  TITLE =        {Noise analysis of bimodal {S}tokes communications},
  JOURNAL =      {arXiv:},
  YEAR =         {2026},
  volume =       {},
  pages =        {},
}
\end{document}